\PassOptionsToPackage{unicode}{hyperref}
\PassOptionsToPackage{hyphens}{url}
\PassOptionsToPackage{dvipsnames,svgnames,x11names}{xcolor}
\documentclass[
]{article}
\usepackage[margin=1in]{geometry}
\usepackage{amsmath,amssymb}
\usepackage{lmodern}
\usepackage{iftex}
\ifPDFTeX
  \usepackage[T1]{fontenc}
  \usepackage[utf8]{inputenc}
  \usepackage{textcomp} 
\else 
  \usepackage{unicode-math}
  \defaultfontfeatures{Scale=MatchLowercase}
  \defaultfontfeatures[\rmfamily]{Ligatures=TeX,Scale=1}
\fi
\IfFileExists{upquote.sty}{\usepackage{upquote}}{}
\IfFileExists{microtype.sty}{
  \usepackage[]{microtype}
  \UseMicrotypeSet[protrusion]{basicmath} 
}{}
\makeatletter
\@ifundefined{KOMAClassName}{
  \IfFileExists{parskip.sty}{%
    \usepackage{parskip}
  }{
    \setlength{\parindent}{0pt}
    \setlength{\parskip}{6pt plus 2pt minus 1pt}}
}{
  \KOMAoptions{parskip=half}}
\makeatother
\usepackage{xcolor}
\usepackage{graphicx}
\makeatletter
\newsavebox\pandoc@box
\newcommand*\pandocbounded[1]{%
  \sbox\pandoc@box{#1}%
  \Gscale@div\@tempa{\textheight}{\dimexpr\ht\pandoc@box+\dp\pandoc@box\relax}%
  \Gscale@div\@tempb{\linewidth}{\wd\pandoc@box}%
  \ifdim\@tempb\p@<\@tempa\p@\let\@tempa\@tempb\fi
  \ifdim\@tempa\p@<\p@\scalebox{\@tempa}{\usebox\pandoc@box}%
  \else\usebox{\pandoc@box}%
  \fi%
}
\makeatother
\makeatletter
\def\maxwidth{\ifdim\Gin@nat@width>\linewidth\linewidth\else\Gin@nat@width\fi}
\def\maxheight{\ifdim\Gin@nat@height>\textheight\textheight\else\Gin@nat@height\fi}
\makeatother
\setkeys{Gin}{width=\maxwidth,height=\maxheight,keepaspectratio}
\makeatletter
\def\fps@figure{htbp}
\makeatother
\NewDocumentCommand\citeproctext{}{}
\NewDocumentCommand\citeproc{mm}{%
  \begingroup\def\citeproctext{#2}\cite{#1}\endgroup}
\makeatletter
 \let\@cite@ofmt\@firstofone
 \def\@biblabel#1{}
 \def\@cite#1#2{{#1\if@tempswa , #2\fi}}
\makeatother
\newlength{\cslhangindent}
\newlength{\csllabelwidth}
\newenvironment{CSLReferences}[2] 
 {\begin{list}{}{%
  \setlength{\itemindent}{0pt}
  \setlength{\leftmargin}{0pt}
  \setlength{\parsep}{0pt}
  \ifodd #1
   \setlength{\leftmargin}{\cslhangindent}
   \setlength{\itemindent}{-1\cslhangindent}
  \fi
  \setlength{\itemsep}{#2\baselineskip}}}
 {\end{list}}
\usepackage{calc}

\ifLuaTeX
\usepackage[bidi=basic]{babel}
\else
\usepackage[bidi=default]{babel}
\fi
\babelprovide[main,import]{american}

\def\languageshorthands#1{}
\ifLuaTeX
  \usepackage{selnolig}  
\fi
\IfFileExists{bookmark.sty}{\usepackage{bookmark}}{\usepackage{hyperref}}
\IfFileExists{xurl.sty}{\usepackage{xurl}}{} 
\hypersetup{
  pdftitle={phenomxpy: A Python implementation of the IMRPhenomT
waveform models for CPU and GPU},
  pdfauthor={Cecilio García-Quirós},
  pdflang={en-US},
  colorlinks=true,
  linkcolor={Maroon},
  filecolor={Maroon},
  citecolor={Blue},
  urlcolor={Blue},
  pdfcreator={LaTeX via pandoc}}

\title{phenomxpy: A Python implementation of the IMRPhenomT waveform
models for CPU and GPU}

\definecolor{c53baa1}{RGB}{83,186,161}
\definecolor{c202826}{RGB}{32,40,38}
\def \rorglobalscale {0.1}
\newcommand{\rorlogo}{%
\begin{tikzpicture}[y=1cm, x=1cm, yscale=\rorglobalscale,xscale=\rorglobalscale, every node/.append style={scale=\rorglobalscale}, inner sep=0pt, outer sep=0pt]
  \begin{scope}[even odd rule,line join=round,miter limit=2.0,shift={(-0.025, 0.0216)}]
    \path[fill=c53baa1,nonzero rule,line join=round,miter limit=2.0] (1.8164, 3.012) -- (1.4954, 2.5204) -- (1.1742, 3.012) -- (1.8164, 3.012) -- cycle;
    \path[fill=c53baa1,nonzero rule,line join=round,miter limit=2.0] (3.1594, 3.012) -- (2.8385, 2.5204) -- (2.5172, 3.012) -- (3.1594, 3.012) -- cycle;
    \path[fill=c53baa1,nonzero rule,line join=round,miter limit=2.0] (1.1742, 0.0669) -- (1.4954, 0.5588) -- (1.8164, 0.0669) -- (1.1742, 0.0669) -- cycle;
    \path[fill=c53baa1,nonzero rule,line join=round,miter limit=2.0] (2.5172, 0.0669) -- (2.8385, 0.5588) -- (3.1594, 0.0669) -- (2.5172, 0.0669) -- cycle;
    \path[fill=c202826,nonzero rule,line join=round,miter limit=2.0] (3.8505, 1.4364).. controls (3.9643, 1.4576) and (4.0508, 1.5081) .. (4.1098, 1.5878).. controls (4.169, 1.6674) and (4.1984, 1.7642) .. (4.1984, 1.8777).. controls (4.1984, 1.9719) and (4.182, 2.0503) .. (4.1495, 2.1132).. controls (4.1169, 2.1762) and (4.0727, 2.2262) .. (4.0174, 2.2635).. controls (3.9621, 2.3006) and (3.8976, 2.3273) .. (3.824, 2.3432).. controls (3.7505, 2.359) and (3.6727, 2.367) .. (3.5909, 2.367) -- (2.9676, 2.367) -- (2.9676, 1.8688).. controls (2.9625, 1.8833) and (2.9572, 1.8976) .. (2.9514, 1.9119).. controls (2.9083, 2.0164) and (2.848, 2.1056) .. (2.7705, 2.1791).. controls (2.6929, 2.2527) and (2.6014, 2.3093) .. (2.495, 2.3487).. controls (2.3889, 2.3881) and (2.2728, 2.408) .. (2.1468, 2.408).. controls (2.0209, 2.408) and (1.905, 2.3881) .. (1.7986, 2.3487).. controls (1.6925, 2.3093) and (1.6007, 2.2527) .. (1.5232, 2.1791).. controls (1.4539, 2.1132) and (1.3983, 2.0346) .. (1.3565, 1.9436).. controls (1.3504, 2.009) and (1.3351, 2.0656) .. (1.3105, 2.1132).. controls (1.2779, 2.1762) and (1.2338, 2.2262) .. (1.1785, 2.2635).. controls (1.1232, 2.3006) and (1.0586, 2.3273) .. (0.985, 2.3432).. controls (0.9115, 2.359) and (0.8337, 2.367) .. (0.7519, 2.367) -- (0.1289, 2.367) -- (0.1289, 0.7562) -- (0.4837, 0.7562) -- (0.4837, 1.4002) -- (0.6588, 1.4002) -- (0.9956, 0.7562) -- (1.4211, 0.7562) -- (1.0118, 1.4364).. controls (1.1255, 1.4576) and (1.2121, 1.5081) .. (1.2711, 1.5878).. controls (1.2737, 1.5915) and (1.2761, 1.5954) .. (1.2787, 1.5991).. controls (1.2782, 1.5867) and (1.2779, 1.5743) .. (1.2779, 1.5616).. controls (1.2779, 1.4327) and (1.2996, 1.3158) .. (1.3428, 1.2113).. controls (1.3859, 1.1068) and (1.4462, 1.0176) .. (1.5237, 0.944).. controls (1.601, 0.8705) and (1.6928, 0.8139) .. (1.7992, 0.7744).. controls (1.9053, 0.735) and (2.0214, 0.7152) .. (2.1474, 0.7152).. controls (2.2733, 0.7152) and (2.3892, 0.735) .. (2.4956, 0.7744).. controls (2.6016, 0.8139) and (2.6935, 0.8705) .. (2.771, 0.944).. controls (2.8482, 1.0176) and (2.9086, 1.1068) .. (2.952, 1.2113).. controls (2.9578, 1.2253) and (2.9631, 1.2398) .. (2.9681, 1.2544) -- (2.9681, 0.7562) -- (3.3229, 0.7562) -- (3.3229, 1.4002) -- (3.4981, 1.4002) -- (3.8349, 0.7562) -- (4.2603, 0.7562) -- (3.8505, 1.4364) -- cycle(0.9628, 1.7777).. controls (0.9438, 1.7534) and (0.92, 1.7357) .. (0.8911, 1.7243).. controls (0.8623, 1.7129) and (0.83, 1.706) .. (0.7945, 1.7039).. controls (0.7588, 1.7015) and (0.7252, 1.7005) .. (0.6932, 1.7005) -- (0.4839, 1.7005) -- (0.4839, 2.0667) -- (0.716, 2.0667).. controls (0.7477, 2.0667) and (0.7805, 2.0643) .. (0.8139, 2.0598).. controls (0.8472, 2.0553) and (0.8768, 2.0466) .. (0.9025, 2.0336).. controls (0.9282, 2.0206) and (0.9496, 2.0021) .. (0.9663, 1.9778).. controls (0.9829, 1.9534) and (0.9914, 1.9209) .. (0.9914, 1.8799).. controls (0.9914, 1.8362) and (0.9819, 1.8021) .. (0.9628, 1.7777) -- cycle(2.6125, 1.3533).. controls (2.5889, 1.2904) and (2.5553, 1.2359) .. (2.5112, 1.1896).. controls (2.4672, 1.1433) and (2.4146, 1.1073) .. (2.3529, 1.0814).. controls (2.2916, 1.0554) and (2.2228, 1.0427) .. (2.1471, 1.0427).. controls (2.0712, 1.0427) and (2.0026, 1.0557) .. (1.9412, 1.0814).. controls (1.8799, 1.107) and (1.8272, 1.1433) .. (1.783, 1.1896).. controls (1.7391, 1.2359) and (1.7052, 1.2904) .. (1.6817, 1.3533).. controls (1.6581, 1.4163) and (1.6465, 1.4856) .. (1.6465, 1.5616).. controls (1.6465, 1.6359) and (1.6581, 1.705) .. (1.6817, 1.7687).. controls (1.7052, 1.8325) and (1.7388, 1.8873) .. (1.783, 1.9336).. controls (1.8269, 1.9799) and (1.8796, 2.0159) .. (1.9412, 2.0418).. controls (2.0026, 2.0675) and (2.0712, 2.0804) .. (2.1471, 2.0804).. controls (2.223, 2.0804) and (2.2916, 2.0675) .. (2.3529, 2.0418).. controls (2.4143, 2.0161) and (2.467, 1.9799) .. (2.5112, 1.9336).. controls (2.5551, 1.8873) and (2.5889, 1.8322) .. (2.6125, 1.7687).. controls (2.636, 1.705) and (2.6477, 1.6359) .. (2.6477, 1.5616).. controls (2.6477, 1.4856) and (2.636, 1.4163) .. (2.6125, 1.3533) -- cycle(3.8015, 1.7777).. controls (3.7825, 1.7534) and (3.7587, 1.7357) .. (3.7298, 1.7243).. controls (3.701, 1.7129) and (3.6687, 1.706) .. (3.6333, 1.7039).. controls (3.5975, 1.7015) and (3.5639, 1.7005) .. (3.5319, 1.7005) -- (3.3226, 1.7005) -- (3.3226, 2.0667) -- (3.5547, 2.0667).. controls (3.5864, 2.0667) and (3.6192, 2.0643) .. (3.6526, 2.0598).. controls (3.6859, 2.0553) and (3.7155, 2.0466) .. (3.7412, 2.0336).. controls (3.7669, 2.0206) and (3.7883, 2.0021) .. (3.805, 1.9778).. controls (3.8216, 1.9534) and (3.8301, 1.9209) .. (3.8301, 1.8799).. controls (3.8301, 1.8362) and (3.8206, 1.8021) .. (3.8015, 1.7777) -- cycle;
  \end{scope}
\end{tikzpicture}
}

\usepackage[affil-it]{authblk}
\usepackage{orcidlink}
\author[1]{Cecilio García-Quirós%
    \,\orcidlink{0000-0002-8059-2477}\,%
    }

\affil[1]{Departament de Física, Universitat de les Illes Balears, IAC3
-- IEEC, Crta. Valldemossa km 7.5, E-07122 Palma, Spain%
    \,\protect\href{https://ror.org/03e10x626}{\protect\rorlogo}\,%
  }
\date{18 December 2026}

\begin{document}
\maketitle

\section{Summary}\label{summary}

When two black holes orbit each other and merge, they emit gravitational
waves: small ripples in spacetime that detectors on Earth and, in the
coming decade, in space can measure. To find these signals in noisy data
and to work out the masses and spins of the black holes that produced
them, scientists compare the data with millions of theoretical
predictions of the signal, called waveforms. Waveform models must
therefore be both accurate and fast.

\texttt{phenomxpy} is a Python package that computes the
gravitational-wave signal of merging black-hole binaries with the
IMRPhenomT family of phenomenological waveform models
(\citeproc{ref-Estelles2021}{Estellés et al., 2021};
\citeproc{ref-Estelles2022a}{Estellés, Husa, et al., 2022};
\citeproc{ref-Estelles2022b}{Estellés, Colleoni, et al., 2022}). The
family describes binaries with spins aligned with the orbital angular
momentum (IMRPhenomT), the higher harmonics of the signal
(IMRPhenomTHM), and binaries whose spins make the orbital plane precess
(IMRPhenomTP and IMRPhenomTPHM). The models are written directly in the
time domain, so every time sample of the signal can be evaluated
independently. \texttt{phenomxpy} builds on this property: the same code
runs on CPUs, compiled with \texttt{numba} (\citeproc{ref-Lam2015}{Lam
et al., 2015}), and on GPUs, with \texttt{cupy}
(\citeproc{ref-Okuta2017}{Okuta et al., 2017}), and evaluates the signal
on any time grid the user provides.

Version 2.3.0 of \texttt{phenomxpy}, described here, covers the
quasi-circular IMRPhenomT models. The package was built for, and first
used in, the first GPU-accelerated Bayesian parameter estimation of
massive black-hole binaries for the Laser Interferometer Space Antenna
(LISA) (\citeproc{ref-Colpi2024}{Colpi et al., 2024}) that includes
higher harmonics, spin precession and the full time-domain response of
the instrument (\citeproc{ref-GarciaQuiros2025}{García-Quirós et al.,
2025}). \texttt{phenomxpy} is an official waveform generator for massive
black-hole binaries in the LISA Distributed Data Processing Centre
(DDPC).

\section{Statement of need}\label{statement-of-need}

The IMRPhenomT models were first implemented in C within the LIGO
Algorithm Library, LALSuite (\citeproc{ref-LALSuite}{LIGO Scientific
Collaboration, 2018}), which is designed for the needs of ground-based
detectors. LISA data analysis has different requirements. Signals from
massive black-hole binaries can stay in the LISA band for weeks to
months, so a waveform may hold many millions of samples. Parameter
estimation evaluates such waveforms millions of times, which is only
affordable if each evaluation is fast. Holding all the samples at once,
for every harmonic, can also exhaust the memory of a computing node or a
GPU. LISA analyses will therefore need faster, more efficient waveform
generation, together with ways to control the memory it uses. LISA's
simulation and analysis pipelines are mostly written in Python and run
increasingly on GPUs, and they need physical constants and conventions
that match the rest of the LISA software. Third-generation ground-based
detectors such as the Einstein Telescope (\citeproc{ref-Abac2026}{Abac
et al., 2026}) and Cosmic Explorer (\citeproc{ref-Evans2021}{Evans et
al., 2021}) will face the same problems of speed and memory: their
sensitivity at low frequencies will keep binary black holes in band for
minutes and binary neutron stars for hours, much longer than in current
detectors.

\texttt{phenomxpy} meets these needs. It gives the time-domain modes
\(h_{\ell m}(t)\) and the polarizations \(h_+(t)\), \(h_\times(t)\) on
any user-supplied time array, on CPU or GPU, from one pure-Python code
base that is easy to install, read and extend. Compiled loops on the CPU
and array operations on the GPU make each evaluation fast. Because any
time array is accepted, a long signal can be generated piece by piece,
in chunks of time that fit in memory. Its target users are researchers
who build data sets and develop analysis pipelines for LISA and
third-generation detectors, or run parameter estimation with the
IMRPhenomT models in ground-based data and want a Python implementation
that can be modified and accelerated.

\section{State of the field}\label{state-of-the-field}

Several open-source codes provide waveforms for LISA and ground-based
analyses. LALSuite (\citeproc{ref-LALSuite}{LIGO Scientific
Collaboration, 2018}) holds the reference C implementations of the
IMRPhenom families, including IMRPhenomT and the frequency-domain
IMRPhenomXPHM (\citeproc{ref-Pratten2021}{Pratten et al., 2021}), and
exposes them to Python through SWIG wrappers and the \texttt{gwsignal}
interface. \texttt{BBHx} (\citeproc{ref-Katz2020}{Katz et al., 2020})
and \texttt{lisabeta} (\citeproc{ref-Marsat2021}{Marsat et al., 2021})
provide fast frequency-domain waveforms together with the LISA response
for massive black-hole binaries, and \texttt{BBHx} runs on GPUs.
\texttt{ripple} (\citeproc{ref-Edwards2024}{Edwards et al., 2024})
implements several frequency-domain IMRPhenom models in JAX, making them
differentiable and hardware accelerated.

The IMRPhenomT models are written in the time domain. They suit LISA
pipelines that apply the instrument response in the time domain, and
they handle precession directly, without the stationary-phase
approximations that frequency-domain models need. Their C implementation
in LALSuite could not serve these pipelines: its interfaces are tied to
LALSuite's data structures and uniform sampling, and it cannot run on
GPUs. \texttt{phenomxpy} follows that implementation but does not copy
it exactly: it fixes bugs found in the C code, makes some calculations
numerically more stable, and replaces some algorithms with faster or
more accurate ones. For example, it represents the rotation of the
co-precessing modes to the inertial frame with unit quaternions
(\citeproc{ref-Boyle2014}{Boyle et al., 2014}) and, for the default
precession prescription, builds them directly from the evolved orbital
frame, without computing Euler angles. Its documentation lists these
differences.

\texttt{phenomxpy} was the first Python implementation of the IMRPhenomT
family to run on both CPU and GPU. Two JAX implementations based on it
have since appeared for LISA applications: \texttt{Phentax}
(\citeproc{ref-Santini2026}{Santini et al., 2026}), for aligned spins,
and \texttt{phenjax} (\citeproc{ref-Begnoni2026}{Begnoni, 2026}), which
adds precession with the next-to-next-to-leading-order (NNLO) and
multiple-scale analysis (MSA) angles but not yet the numerical spin
evolution. They add automatic differentiation and batching over many
waveforms. \texttt{phenomxpy} is still the only implementation of the
complete family, including the default precession angles from the
numerical spin evolution. It is the reference against which both JAX
codes are validated, the code base where new IMRPhenomT models are
developed, and a NumPy-style package with no JAX dependency.

\section{Software design}\label{software-design}

\texttt{phenomxpy} is organized in layers. \texttt{IMRPhenomT} builds
one aligned-spin harmonic: the dominant \((2,2)\) mode or one of the
subdominant \((2,1)\), \((3,3)\), \((4,4)\) and \((5,5)\) modes. It
computes the coefficients of the phase and amplitude ansätze of that
harmonic and evaluates them on the time array. \texttt{IMRPhenomTHM}
combines one \texttt{IMRPhenomT} object per harmonic.
\texttt{IMRPhenomTPHM} builds the co-precessing modes with
\texttt{IMRPhenomTHM} and rotates them to the inertial frame, and
\texttt{IMRPhenomTP} is the same model restricted to the \((2,\pm2)\)
co-precessing modes. All four public classes inherit from a parent
class, \texttt{\_PhenomT}, which holds only what they share: handling
the time array, conditioning the polarizations and taking their Fourier
transform. The user creates a model with the binary's parameters and
then calls \texttt{compute\_polarizations(times)}, or a method that
returns the modes, such as \texttt{compute\_hlm(times)} in
\texttt{IMRPhenomT}. A uniform grid can be generated internally from a
time step instead.

\begin{figure}
\centering
\pandocbounded{\includegraphics[keepaspectratio]{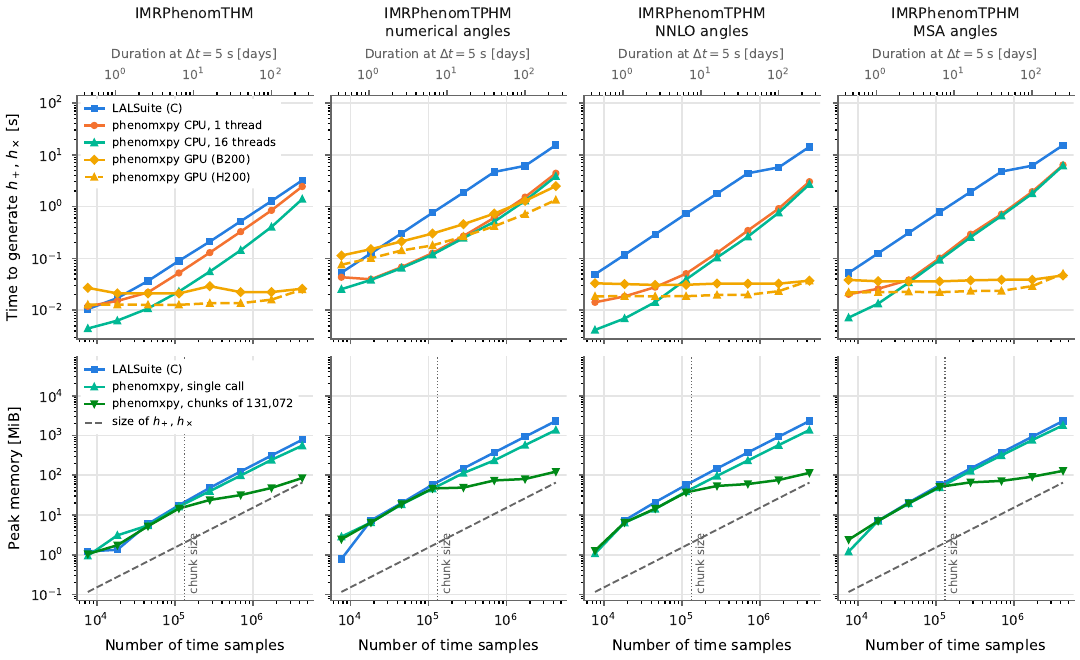}}
\caption{Generation of \(h_+\), \(h_\times\) for a massive black-hole
binary (total mass \(2\times10^6\,M_\odot\), mass ratio 2, precessing
spins, of which IMRPhenomTHM uses only the aligned components) sampled
every 5 s; the starting frequency sets the number of samples, and the
top axes give the corresponding duration. Columns: IMRPhenomTHM, and
IMRPhenomTPHM with the numerical (default), NNLO and MSA precession
angles. Top: time per call, including the set-up of the model, for
LALSuite and for \texttt{phenomxpy} on CPU and GPU. LALSuite runs on one
core, so the single-thread curve is the like-for-like comparison, and
also the setting of each process in an MPI-parallel sampler; only the
compiled loops over time use further threads, which gain less than a
factor of 2 here. The numerical angles integrate the spin equations on
the CPU, which limits the gain on the GPU. Bottom: peak memory of
LALSuite and of \texttt{phenomxpy} on CPU when the signal is generated
in one call or in chunks of 131,072 samples (dotted vertical line); the
dashed line is the size of the returned \(h_+\), \(h_\times\), which all
runs keep in memory. Measured on the TalaIA supercomputer: the times on
a node with an NVIDIA B200 GPU and an Intel Xeon Platinum 8592V CPU, the
GPU times also on a node with an NVIDIA H200 NVL GPU and an AMD EPYC
9565 CPU, and the memory on a node with an AMD EPYC 9655 CPU. The
scripts and data are in the \texttt{papers/joss-2026/figures} folder of
the \texttt{phenomxpy} repository.\label{fig:benchmarks}}
\end{figure}

Once a model is set up, each time sample is evaluated independently, so
the code is parallel over the time array. The one sequential step, the
integration of the spin-precession equations for the default precession
angles, runs on the solver's own adaptive steps, whatever the requested
times are, and its solution is then interpolated at those times. The
package is built on NumPy (\citeproc{ref-Harris2020}{Harris et al.,
2020}) and SciPy (\citeproc{ref-Virtanen2020}{Virtanen et al., 2020}).
The CPU path compiles its hot loops over time with \texttt{numba} by
default and runs them on several threads; the threading can be switched
off when each process of an MPI-parallel sampler should use a single
core. The GPU path swaps the array backend for \texttt{cupy}, with no
separate GPU code base to maintain. The top row of
\autoref{fig:benchmarks} compares both with LALSuite. On NVIDIA B200 and
H200 GPUs, a signal of 4.3 million samples takes 0.03--0.05 s with
IMRPhenomTHM and with the NNLO and MSA angles, about 120 times faster
than LALSuite on one core for IMRPhenomTHM and 300--400 times faster for
IMRPhenomTPHM. With the numerical angles the integration on the CPU sets
the cost, 1.3 s on the H200 node and 2.5 s on the B200 node.

Accepting arbitrary time arrays came at little cost, because the
IMRPhenomT models are built, for the most part, from closed-form
expressions in time: the waveform at a given time does not depend on
having computed it at earlier times. This has two uses. A long waveform
can be split into consecutive chunks of time and generated one chunk at
a time, so the working memory of each call is set by the chunk size and
not by the length of the signal (\autoref{fig:benchmarks}, bottom row).
The signal can also be evaluated directly on the grids that other
software needs, such as the times at which the LISA response and
time-delay interferometry sample the waveform, without interpolating
from a uniform grid.

The precession module supports three prescriptions for the precession
angles that rotate the co-precessing modes to the inertial frame. The
default, introduced for IMRPhenomTPHM
(\citeproc{ref-Estelles2022b}{Estellés, Colleoni, et al., 2022}),
integrates the post-Newtonian spin-precession equations numerically in
the SpinTaylorT4 form (\citeproc{ref-Buonanno2003}{Buonanno et al.,
2003}, \citeproc{ref-Buonanno2009}{2009}) and builds the rotation from
the evolved orbital frame. The others are the analytical MSA
(\citeproc{ref-Chatziioannou2017}{Chatziioannou et al., 2017}) and NNLO
angles, both also available in IMRPhenomXPHM
(\citeproc{ref-Pratten2021}{Pratten et al., 2021}). Frame rotations use
quaternions and Wigner-D matrices, and the final spin of the remnant can
be estimated in several ways.

Auxiliary modules provide Fourier transforms for frequency-domain
output, and a configurable source of physical constants:
\texttt{lisaconstants}, \texttt{astropy} or built-in values, chosen at
import. Two plugins connect \texttt{phenomxpy} to other software: a
\texttt{gwtemplate} plugin, the interface used in LISA DDPC workflows,
and a \texttt{gwsignal} plugin, which makes the models available through
LALSuite's Python waveform interface. The package is released under the
Apache 2.0 license and hosted publicly on GitLab, with continuous
integration, test coverage reports and Sphinx documentation that
includes worked examples.

\section{Research impact statement}\label{research-impact-statement}

\texttt{phenomxpy} was written for the first GPU-accelerated Bayesian
parameter estimation of LISA massive black-hole binaries that includes
higher harmonics, spin precession and the full time-domain response of
the instrument (\citeproc{ref-GarciaQuiros2025}{García-Quirós et al.,
2025}). There, its GPU path generated waveforms about two orders of
magnitude faster than the LALSuite implementation of IMRPhenomT, which
made the analysis feasible.

\texttt{phenomxpy} is also an official waveform generator for massive
black-hole binaries in the LISA DDPC. Its code and results were reviewed
for the DDPC. The review compared \texttt{phenomxpy} with LALSuite and
with numerical-relativity waveforms; checked its numerical stability
under small perturbations of the parameters; tested custom time arrays,
chunked generation and the agreement between CPU and GPU; ran parameter
estimation for ground-based detectors and LISA; and measured its run
time and memory use. The review material is public at
\url{https://gitlab.com/imrphenom-dev/reviews/qc-phenomt}.
\texttt{phenomxpy} generated the massive black-hole binary signals of
Mojito Light (\citeproc{ref-MojitoLight}{Babak et al., 2026}), the first
common mock data set of the DDPC, which LISA analysis pipelines use to
develop and test their global fits. Generating these long signals in
chunks of time kept their memory use manageable, which made
\texttt{phenomxpy} the only waveform generator that could be used for
them in Mojito Light. \texttt{phenomxpy} will also be used to generate
the next, larger data set, Mojito Heavy. Earlier versions of the code,
not yet public at the time, were used with IMRPhenomTHM and
IMRPhenomTPHM to reanalyze the events of the GWTC-4.0 catalog
(\citeproc{ref-Xu2026}{Xu et al., 2026}).

\texttt{phenomxpy} is also the code base on which new phenomenological
models are being developed. Several are already implemented, though not
yet in a public release: the eccentric models IMRPhenomTEHM
(\citeproc{ref-Planas2025a}{Planas et al., 2026}) and IMRPhenomXE
(\citeproc{ref-RamosBuades2026}{Ramos-Buades et al., 2026}), with their
multipolar and precessing extensions, and the full \((2,0)\) mode, which
carries the gravitational-wave memory, for IMRPhenomTHM, IMRPhenomTPHM
and IMRPhenomTEHM (\citeproc{ref-RosselloSastre2024}{Rosselló-Sastre et
al., 2024}; \citeproc{ref-RosselloSastre2026b}{Rosselló-Sastre,
Ramos-Buades, et al., 2026};
\citeproc{ref-RosselloSastre2025a}{Rosselló-Sastre \& Husa, 2025}). They
have been used to search gravitational-wave events for orbital
eccentricity (\citeproc{ref-Planas2025b}{Planas, Ramos-Buades, et al.,
2025}; \citeproc{ref-Planas2025c}{Planas, Husa, et al., 2025};
\citeproc{ref-Razkin2026}{Razkin-Zufiaur et al., 2026};
\citeproc{ref-Xu2026}{Xu et al., 2026}), and to study the measurability
of the \((2,0)\) mode and search for it
(\citeproc{ref-RosselloSastre2025b}{Rosselló-Sastre et al., 2025};
\citeproc{ref-RosselloSastre2026a}{Rosselló-Sastre, Husa, et al., 2026};
\citeproc{ref-RosselloSastre2026b}{Rosselló-Sastre, Ramos-Buades, et
al., 2026}). They will be added to public releases as new classes on the
same base.

\section{AI usage disclosure}\label{ai-usage-disclosure}

The code was first implemented by the author without generative AI. More
recently, AI tools have helped to review the code, to implement some bug
fixes and small features, and to improve the documentation. The
benchmark scripts of \autoref{fig:benchmarks} and a first draft of this
paper were written with the help of Claude (Anthropic) from the package
documentation and information supplied by the author. The author
reviewed, corrected and approved all of the text.

\section{Acknowledgements}\label{acknowledgements}

The author thanks Héctor Estellés, who developed the IMRPhenomT models
and implemented them in LALSuite, the code on which \texttt{phenomxpy}
is based.

The author thanks Eleanor Hamilton, Antoni Ramos-Buades, Héctor
Estellés, Jorge Valencia, Maria Rosselló-Sastre and Jonathan E. Thompson
for their work reviewing \texttt{phenomxpy} for the LISA DDPC, and Henri
Inchauspé for useful discussions and reporting a bug.

Cecilio García-Quirós is supported by the Spanish Ministerio de Ciencia,
Innovación y Universidades (Beatriz Galindo, BG24/00137), co-financed by
UIB. The author acknowledges support from the Spanish Agencia Estatal de
Investigación grant PID2025-170644NA-I00.

The author gratefully acknowledges the supercomputing resources provided
by the Balearic Islands Centre for Supercomputing and AI (BSAI). The
benchmarks were run in the GPP and ACC partitions of the TalaIA
supercomputer.

\section*{References}\label{references}
\addcontentsline{toc}{section}{References}

\protect\phantomsection\label{refs}

\end{document}